\documentclass[acmsmall, screen, nonacm]{acmart} 
\AtBeginDocument{%
  }

\usepackage{xcolor}

\newcommand{\rewrite}[2][]{%
  \textcolor{red}{[#2]}%
  \if\relax\detokenize{#1}\relax\else
    \textcolor{blue}{\textsuperscript{\,#1}}%
  \fi
}

\setcopyright{acmlicensed}
\copyrightyear{2025}
\acmYear{2025}
\acmDOI{XXXXXXX.XXXXXXX}

\usepackage{tikz}
\usetikzlibrary{arrows.meta,decorations.pathreplacing,shapes.misc}

\acmJournal{TOMS}
\acmVolume{0}
\acmNumber{0}
\acmArticle{0}
\acmMonth{0}

\usepackage{cleveref}
\usepackage{thmtools} 
\usepackage{tikz}
\usepackage{mathtools} 
\usepackage{pgfplots}
\usepackage{siunitx}
\pgfplotsset{compat=1.16}
\usepackage{makecell}
\usepackage{xspace} 
\newcommand{\matlab}{MATLAB\textsuperscript{\textregistered}\xspace}
\newcommand{\maple}{Maple\texttrademark\xspace}

\begin{document}

\title{kdsplines: Stable Computation of Interpolating Splines in Knot-Derivative Representation}

\author{Philipp Hartmann}
\authornote{Both authors contributed equally to this research.}
\email{philipp.hartmann@uni-bielefeld.de}
\author{Felix Störck}
\authornotemark[1]
\email{fstoerck@techfak.uni-bielefeld.de}
\affiliation{%
  \institution{CITEC, Bielefeld University}
  \city{Bielefeld}
  \state{NRW}
  \country{Germany}
}
\author{Jannick Stranghöner}
\author{Barbara Hammer}
\affiliation{%
	\institution{CITEC, Bielefeld University}
	\city{Bielefeld}
	\country{Germany}
}
\author{Klaus Neumann}
\affiliation{%
  \institution{CITEC, Bielefeld University and Fraunhofer IOSB-INA}
  \country{Germany}
}

\renewcommand{\shortauthors}{Hartmann, Störck et al.}

\begin{abstract}
Interpolating splines are used in many domains, from industrial robotics to boundary value problems. 
While higher degree splines are smoother and have more degrees of freedom, they are well known to be numerically unstable.
We show, that the de facto standard for computing interpolating splines, B-spline collocation, can become inaccurate already at low spline degrees. 
Instead, we set up the linear system in \emph{knot-derivative (KD) coordinates}, with the even-order derivatives at the knots as unknowns. 
This generalizes the classic formulation of cubic splines to arbitrary degree, arbitrary knots, and derivative boundary conditions (BC), and yields a banded system with bandwidth at most $3\lfloor d/2\rfloor + 1$. 
We further improve both formulations with iterative refinement (IR).
On a large set of random problems, KD+IR is the most accurate method on most problems, ahead of SciPy, \matlab, and \maple.
Our implementation is open source, available at \url{github.com/Felix-St/kdsplines} and via \texttt{pip install kdsplines}.
\end{abstract}

\ccsdesc[500]{Mathematics of computing~Interpolation}
\ccsdesc[300]{Mathematics of computing~Mathematical software}


\keywords{splines, interpolation, high-degree splines, numerical stability.}


\maketitle

\begin{figure}[!h]
    \centering
    \includegraphics[width=1\textwidth]{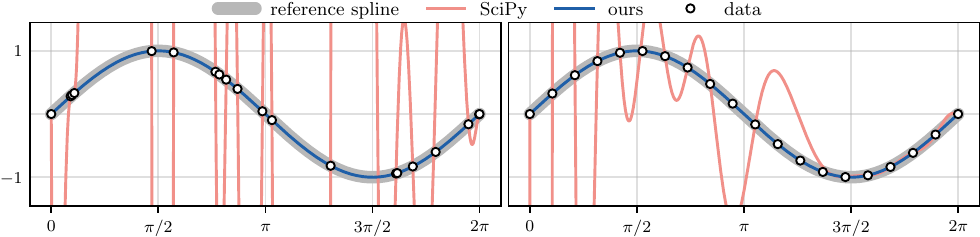}
    \caption{Qualitative illustration of two failure cases of SciPy for a degree-11 spline (left) and a degree-21 (right) with natural BC. Our method finds a better solution than SciPy, matching the reference spline.}
    \label{fig:vis_abstract}
\end{figure}

\section{Introduction}
In many applications only samples of a function are available: measurements of a physical process, waypoints of a trajectory, or values computed at discrete points.
\emph{Interpolation} constructs a function that passes exactly through these samples and fills the gaps using additional assumptions, typically about smoothness.
This distinguishes it from \emph{approximation}, which expects noisy data and only asks the function to stay close to the samples.

Splines interpolate with piecewise polynomials of fixed degree $d$ that are joined smoothly at the data points.
The idea has a rich history and has been extended in many directions, but most work, and nearly all software, concentrates on low degrees, above all on the cubic spline.
The name comes from the flexible strips that draftsmen bent through fixed points to draw smooth curves \cite[Chapter 3.1]{schoenberg_contributions_1946}.
Today the word covers many constructions, several of which do not interpolate; we focus on the \emph{classical interpolating spline} and delimit it from the other types in \Cref{sec:rel_work}.

Higher degrees are needed whenever more than two derivatives must be smooth or prescribed.
In robotics, trajectories of degree $2k-1$ minimize the integrated squared $k$-th derivative \cite{wang_geometrically_2022}, and minimum-snap planning uses polynomial pieces of degree seven and higher \cite{richter_polynomial_2016}.
Spline methods for boundary value problems use splines of degree up to $13$ \cite{akram_nonic_2006,siddiqi_solutions_2006}, and high-degree splines provide accurate derivative estimates from sampled data \cite{pepin_high-degree_2022}.
The standard way to compute such splines is to make use of the B-spline basis which yields a linear problem to solve for \cite{de_boor_practical_2001}.

The de facto standard for this is SciPy's \texttt{make\_interp\_spline} \cite{virtanen_scipy_2020} which works for arbitrary degrees and arbitrary derivative boundary conditions (BC).
It is however possible to identify failure cases of the used representation and implementation -- see \Cref{fig:vis_abstract}.
That high-degree interpolating splines are numerically delicate has been known since the work of \citet{spath_numerical_1971}, and recent work still describes them as difficult to obtain accurately \cite{pepin_high-degree_2022}.
We therefore compute the spline in different coordinates.
Instead of B-spline coefficients, the unknowns are the even-order derivatives $s^{(2j)}(x_i)$ at the knots.
For cubic splines this is the classical formulation in terms of second derivatives \cite{ahlberg_theory_1967,wolberg_cubic_1988}; we extend it to arbitrary degrees.
Every polynomial then follows from explicit formulas in these values, the resulting system is about half the size of the naive system (see \Cref{sec:kdsystem}).

\subsection{Goal and Contribution}
Our contributions are the following:
\begin{itemize}
    \item \textbf{Formulation.} We derive interpolating splines of arbitrary degree in knot-derivative representation, for arbitrary knots and derivative BC (\Cref{sec:methodology}).
    We prove that the resulting linear \emph{Knot Derivative System} can be written as a banded matrix with bandwidth $b=3\lfloor d/2 \rfloor + 1$.
    Degree-specific relations derived in the literature (such as the cubic case) and higher degrees from the boundary-value-problem literature \cite{usmani_use_1992,akram_nonic_2006,siddiqi_solutions_2006,siddiqi_sextic_2007} are special cases.
    
    \item \textbf{Stability analysis.} We compare (\Cref{sec:experiments}) our method against B-splines collocation (SciPy) and other implementations (e.g. \matlab and \maple) by using an exact reference spline computed using rational arithmetic (which is computationally prohibitively expensive in practice). This is done on a curated problem set testing different interpolation conditions; we identify which formulation is beneficial in which setting. In particular, our proposed method achieves the best mean rank across this problem set.

    \item \textbf{Software.} The software is provided in Python (with a C backend option for efficiency); the software is published on GitHub\footnote{github.com/Felix-St/kdsplines} and  distributed via PyPI as \texttt{kdsplines} (installable with \texttt{pip install kdsplines}). 
\end{itemize}

\subsection{Spline Interpolation}
Because the term ``spline'' is used for many constructions (\Cref{sec:rel_work}), we first define precisely which splines this work treats and recall some basic properties:
\begin{definition}[$d$-degree interpolating spline] \label{def:d_spline}
	Let $x_1<x_2<\dots<x_n$ and $y_1,\dots,y_n$ be real numbers.
	A function $S_d:[x_1,x_n]\to\mathbb{R}$ is a \textbf{$d$-degree interpolating spline} if $S_d(x) = s_i(x)$ for $x\in[x_i,x_{i+1})$, $i=1,\dots,n-1$, and $S_d(x_n)=s_{n-1}(x_n)$, with polynomial pieces
	\[
	s_i(x)=\sum_{l=0}^{d}a_{i,l}(x-x_i)^l,
	\]
	and the following conditions hold:
	\begin{enumerate}
		\item \textbf{Interpolation:} $S_d(x_i) = y_i$ for $i=1,\dots,n$. \label{condition1}
		\item \textbf{Continuous coupling:} $S_d^{(\xi)}$ is continuous on $[x_1,x_n]$ for $\xi=0,\dots,d-1$, that is, $S_d$ and its first $d-1$ derivatives are continuous. \label{condition2}
	\end{enumerate}
\end{definition}
\begin{corollary}[Differentiability]
	A $d$-degree interpolating spline (\Cref{def:d_spline}) is $d-1$ times continuously differentiable, $S_d \in C^{d-1}((x_1,x_n))$.
\end{corollary}
Following common usage, we call $x_1,\dots,x_n$ the \emph{knots} which is where the polynomials join and which coincide with the data to interpolate.
\Cref{def:d_spline} does not determine $S_d$ uniquely.
The $n-1$ polynomials have $(d+1)(n-1)$ coefficients in total.
Condition~(\ref{condition1}) imposes $n$ equations, and condition~(\ref{condition2}) imposes $d$ equations at each of the $n-2$ interior knots, one for each order $0,\dots,d-1$.
Subtracting these $n+(n-2)d$ equations from the number of coefficients gives:
\begin{corollary}[Degrees of freedom] \label{corr:dof}
	A $d$-degree interpolating spline (\Cref{def:d_spline}) has $d-1$ degrees of freedom.
\end{corollary}
The remaining $d-1$ degrees of freedom can be fixed in various different ways; here we mainly address what we refer to as ``derivative BC'' which fixes the values of any combination of derivatives at either end, formally:
\begin{definition}[Derivative BC]\label{def:DBC}
$s_1^{(\xi)}(x_1)=\alpha_\xi$ for $\xi\in \Xi_1$ and $s_{n-1}^{(\xi)}(x_n)=\beta_\xi$ for $\xi\in \Xi_n$, with $\Xi_1,\Xi_n\subseteq\{1,\dots,d-1\}$ and $|\Xi_1|+|\Xi_n|=d-1$.
This covers the classical natural and clamped BC as well as arbitrary mixtures. 
\end{definition}
For odd degree, $d-1$ is even, so the BC can be split equally between the two ends, which is the common choice (\Cref{tab:boundary_conditions}).
For even degree, every split is asymmetric; this is one reason why even-degree splines also behave differently in theory (\Cref{sec:ex_uq}).
The use of odd-degrees with a symmetric split is a natural choice in robotics:
\begin{example}[Trajectory planning in robotics]
	Robot motions should be smooth, and consecutive trajectory segments should join without jumps in velocity or acceleration.
	A quintic spline ($d=5$) has $4$ degrees of freedom, which can be used to prescribe velocity and acceleration ($\xi=1,2$) at both ends.
	Trajectories chained together in this way join with continuous acceleration, that is, they are $C^2$ at the junctions.
	Minimum-effort trajectory planners use splines in exactly this way \cite{wang_geometrically_2022}.
\end{example}

\Cref{sec:rel_work} reviews related work, \Cref{sec:methodology} derives the formulation, \Cref{sec:implementation} describes some implementation details, \Cref{sec:experiments} reports the experiments and \Cref{sec:conclusion} summarizes this work as well as giving an outlook on future work.

\begin{table}[t]
    \centering
    \resizebox{\textwidth}{!}{
    \begin{tabular}{l|c|c|c|p{7cm}}
        \toprule
         \textbf{Spline type} & \textbf{Interp./Appr.} & \textbf{Glob./Loc.} & \textbf{Poly.} & \textbf{Comment} \\
         \midrule
         Interpolating splines & Interpolating & Global & Yes & The classical formulation (\Cref{def:d_spline}) and the focus of this work. \\
         \hline
         Smoothing splines & Approximating & Global & Yes & Balance closeness to noisy data against a smoothness penalty \cite{reinsch_smoothing_1967}. \\
         \hline
         B-splines & Approximating & Local & Yes & Basis functions of the spline space with local support; every spline is a linear combination of B-splines. A curve defined by B-spline control points approximates them. \\
         \hline
         Bézier splines & Approximating & Local & Yes & A single polynomial curve in the Bernstein basis is a Bézier curve; a composite of such curves is sometimes called a Bézier spline. A control point affects only its own segment. \\
         \hline
         NURBS & Both & Local & No & Non-uniform rational B-splines, ratios of weighted B-spline sums, which represent conic sections exactly. Mostly defined by control points, but also used for interpolation; the standard in CAD. \\
         \hline
         Hermite splines & Interpolating & Local & Yes & Interpolate prescribed derivatives in addition to values, so each piece depends only on the data at its two ends. Cubic Hermite splines are $C^1$ at the inner knots. \\
         \bottomrule
    \end{tabular}
    }
    \caption{Types of splines, distinguished by whether they interpolate or only approximate the data, whether changing one data point or parameter affects the whole curve (global) or only nearby pieces (local), and whether the pieces are polynomials.}
    \label{tab:different_spline_types}
\end{table}

\section{Related Work}\label{sec:rel_work}
Research on splines has a long history that we cannot cover completely; the classical references are \citet{ahlberg_theory_1967}, \citet{spath_one_1995}, and \citet{de_boor_practical_2001}.
We summarize what this work builds on, with a focus on \emph{interpolating polynomial splines of arbitrary degree}: representations of splines (\Cref{sec:spl_fnd}), existence and uniqueness (\Cref{sec:ex_uq}), work on higher degrees (\Cref{sec:relwork_hds}) and related formulations in terms of derivatives at the knots (\Cref{sec:rel_knotderiv}).

\subsection{Spline Foundations}\label{sec:spl_fnd}
Schoenberg introduced the term ``spline'' in his work on the approximation of equidistant data \cite{schoenberg_contributions_1946,schoenberg_contributions_1946-1}, and the book by \citet{ahlberg_theory_1967} established the topic in the scientific community.
As of today, different flavours of splines exist; \Cref{tab:different_spline_types} gives an overview of constructions that are called splines.
They mostly differ in the type of function used, in whether they interpolate the data (match the $y_i$ exactly) or only approximate them, and in whether changing a data point, knot, or boundary condition affects the whole curve or only nearby pieces.
We refer to the splines considered in this work, i.e. from \Cref{def:d_spline}, as \emph{interpolating splines} (though other spline formulations exist that also interpolate).
Their pieces are coupled through the continuity conditions, so changing one data point or boundary condition changes every piece: interpolating splines are global (assuming $d>2$).
A polynomial is most commonly written in the monomial \emph{power basis} $(1,x,\dots,x^d)$.
It can also be written in the Bernstein basis, which gives a Bernstein--Bézier polynomial; this representation defines Bézier curves, and a composite of Bézier curves is sometimes called a Bézier spline.

Every polynomial spline can also be written in terms of B-splines, piecewise polynomials with local support that form a basis of the space of splines of a given degree, knots, and continuity, such as the splines of \Cref{def:d_spline} \cite[Ch.~8, 9]{de_boor_practical_2001}; the ``B'' stands for ``basis''.
B-splines are defined and evaluated by the Cox--de Boor recursion \cite{de_boor_practical_2001}, and much of the theory of existence and uniqueness (\Cref{sec:ex_uq}) was developed in this representation.
A spline written as a linear combination of B-splines is sometimes itself called a B-spline, although it is generally not one \cite{de_boor_practical_2001}.
In this work we use only the local power form of \Cref{def:d_spline}. Some authors allow to combine different polynomial degrees \cite[Ch.~10.1.7]{engeln-mullges_numerik-algorithmen_2011}; here all polynomials have the same degree.

\subsection{Existence, Uniqueness and Minimum Norm}\label{sec:ex_uq}
For odd degree with natural or clamped BC, the interpolating spline exists and is unique \cite{de_boor_best_1963}.
For even degree the situation is more complicated, since a solution need not exist \cite[Ch.~4.1]{ahlberg_theory_1967}.
With periodic BC, existence can be proven for even degree on an even number of knots and for odd degree on equidistant knots \cite[p.~135]{ahlberg_theory_1967}; for even degree, this requires the modification of \citet{subbotin_piecewise-polynomial_1967}, which interpolates at the midpoints between the knots.

\Cref{tab:boundary_conditions} lists the classical BC.
Our formulation admits any choice of $d-1$ of the $2(d-1)$ derivatives of orders $1,\dots,d-1$ at the two end knots (\Cref{sec:meth_boundcond}), and it treats even-degree splines that interpolate \emph{at} the knots rather than at the midpoints.
For these arbitrary combinations, and for even degree, the classical theorems no longer guarantee existence - however, we will later find (see \Cref{sec:experiments}) this to be unproblematic in most cases in practice.

\subsubsection{Minimum number of Knots}\label{sec:min_num_knots}
For odd degree, the spline with clamped BC exists uniquely for any knots
\cite[Thm.~5.8.1]{ahlberg_theory_1967} while natural BC require at least $\lceil d/2\rceil$ knots \cite[p.~114 and Thm.~5.8.1]{ahlberg_theory_1967}.
For other combinations of derivative orders and for even degree we refer to the general spline literature, in some cases no general statement might exist, yet in practice we did not encounter issues when choosing $n>d$ as a heuristic.

\begin{table}[]
    \centering
    \resizebox{\textwidth}{!}{
    \begin{tabular}{l|l|p{5cm}}
        \toprule
         \textbf{Boundary condition} & \textbf{Mathematical expression} & \textbf{Comment} \\
         \midrule
         Natural$^\dagger$ & $s_1^{(\xi)}(x_1)=0,\ s_{n-1}^{(\xi)}(x_n)=0$ for $\xi=\lceil \frac{d}{2}\rceil,\dots,d-1$ & The ends are free, as for a draftsman's elastic spline; for cubic splines, the second derivative vanishes at the ends. \\
         \hline
         Clamped$^\dagger$ & $s_1^{(\xi)}(x_1)=\alpha_\xi,\ s_{n-1}^{(\xi)}(x_n)=\beta_\xi$ for $\xi=1,\dots,\lfloor \frac{d}{2}\rfloor$ & The low-order derivatives at the ends are prescribed (``clamped'') to given values. \\
         \hline
         Periodic & $s_1^{(\xi)}(x_1)=s_{n-1}^{(\xi)}(x_n)$ for $\xi=1,\dots,d-1$ & For periodic data; the derivatives match at the two ends. Requires $y_1=y_n$. \\
         \hline
         Not-a-knot & $s_{i-1}^{(d)}(x_i)=s_i^{(d)}(x_i)$ for $i=2,\dots,\lceil \frac{d}{2}\rceil,\ n-\lceil \frac{d}{2}\rceil+1,\dots,n-1$ & The $d$-th derivative is constant so this forces $\frac{d-1}{2}$ knots on either end to use the same polynomial. \\
         \hline
         \makecell[l]{``Derivative''$^\dagger$ \\ (Arbitrary Mixtures)} & \makecell[l]{$s_1^{(\xi)}(x_1)=\alpha_\xi$ for $\xi\in \Xi_1$ and $s_{n-1}^{(\xi)}(x_n)=\beta_\xi$ for $\xi\in \Xi_n$\\ with $\Xi_1,\Xi_n\subseteq\{1,\dots,d-1\}$ and $|\Xi_1|+|\Xi_n|=d-1$} & Fixing the value of arbitrary derivatives on either end. Includes Natural and Clamped as special cases. \\
         \bottomrule
    \end{tabular}
    }
    \caption{Selection of classical BC for odd-degree splines. For even degree modifications might be necessary; e.g. Natural BC contain one condition too many, so one must be dropped. This work addresses ``Derivative'' conditions where Natural and Clamped are special cases (marked by $\dagger$).}
    \label{tab:boundary_conditions}
\end{table}

\subsubsection{Natural Splines}
Splines with natural BC, \emph{natural splines}, have a minimum norm property as shown by \citet{de_boor_best_1963}.
For $f,g\in C^k([x_1,x_n])$, define the semi-inner product
\begin{equation}
    \langle f,g \rangle_k = \int_{x_1}^{x_n} f^{(k)}(x)\,g^{(k)}(x)\,dx
\end{equation}
and the induced seminorm
\begin{equation}\label{eq:min_norm}
    \lVert f \rVert_k = \langle f,f \rangle_k^{1/2}.
\end{equation}
Let $n\ge k$.
Among all $f\in C^k([x_1,x_n])$ that interpolate the data, the natural spline $S_{2k-1}$ minimizes \Cref{eq:min_norm}:
\begin{align}
    S_{2k-1}&=\operatorname*{argmin}_{f\in C^k([x_1,x_n])} \lVert f \rVert_k \\
    \text{s.t.} & \quad f(x_i)=y_i,\quad i=1,\dots,n. \nonumber
\end{align}
For $k=2$ this is the classical result by \citet{holladay_smoothest_1957} that the natural cubic spline minimizes $\int_{x_1}^{x_n} f''(x)^2\,dx$, a linearization of the bending energy of an elastic strip.

\subsection{Higher-degree Splines}\label{sec:relwork_hds}
Cubic splines are popular not only because they are easy to construct, but also because natural cubic splines are the smoothest interpolants in the sense of \Cref{eq:min_norm} with $k=2$ \cite{holladay_smoothest_1957}.
\citet{de_boor_best_1963} extended this minimum norm property to all odd degrees.
Despite the minimum norm property, the limited precision of the available hardware at that time restricted the numerical study of higher degrees.
The focus later shifted from interpolation to approximation with \emph{smoothing splines} \cite{reinsch_smoothing_1967}, a direction that modern machine learning has largely continued.

Higher degrees have sometimes been considered inadequate for interpolation, mainly because of the risk of overfitting \cite[Ch.~5]{spath_one_1995}.
Whether this actually occurs, however, depends on the complexity of the underlying function, on the noise in the data, and on whether meaningful BC are available.
Higher degrees are well established for boundary value problems: splines of degree four to thirteen have been used to solve differential equations of order up to twelve \cite{usmani_use_1992,siddiqi_sextic_2007,akram_nonic_2006,siddiqi_solutions_2006}, and these are only examples from a larger body of literature.

\subsection{Knot-Derivative Formulations}\label{sec:rel_knotderiv}
Representing a spline by derivative values at the knots is classical for cubics, where the unknowns are either the first or the second derivatives \cite{ahlberg_theory_1967,wolberg_cubic_1988}.
For other degrees, conceptually adjacent ideas have been developed several times, mostly for special cases:
\begin{itemize}
    \item \citet{spath_numerical_1971-1} derived a block-structured system for high-degree interpolating splines with special (``Lidstone'', i.e. every second derivative at the boundaries is specified) end conditions on equidistant knots solved using block relaxation with reported high numerical stability.
    \item \citet{vesely_algorithm_1977} and \citet{cheaito_efficient_2026} represent
each piece by its derivatives at its left knot and  propagate them across the domain by Taylor expansion. 
    \item The boundary-value-problem literature derives, degree by degree, consistency relations between spline values and even-order derivatives at equidistant knots for various different degrees  \cite{usmani_use_1992,siddiqi_sextic_2007,akram_nonic_2006,siddiqi_solutions_2006}.
    \item \citet{pepin_high-degree_2022,pepin_symbolic_2024} represent each piece by a truncated Taylor expansion at the knot, with the derivatives obtained from a discrete Fourier transform. The method requires equidistant knots and estimated boundary derivatives.
    \item In robotics, \citet{richter_polynomial_2016} reparameterize piecewise polynomial trajectories by their free endpoint derivatives, partly for numerical stability at high order, and MINCO \cite{wang_geometrically_2022} computes minimum-effort trajectories of degrees $3,5$ and $7$ in power form with linear complexity.
\end{itemize}
Our formulation differs in that it treats arbitrary degree, arbitrary knots, and arbitrary derivative BC.
To our knowledge, no prior work has developed splines of arbitrary degree within this representation nor provided publicly accessible software.
Further, we provide an empirical analysis of stability against
the B-spline collocation approach and other software implementations (see \Cref{sec:emp_setup}).

\section{Methodology}\label{sec:methodology}
We choose to work with the local power basis of \Cref{def:d_spline}, so clearly it is possible to explicitly write down  all interpolation, continuity and BC directly in the $(d+1)(n-1)$ polynomial coefficients yielding a linear system of size $(d+1)(n-1)\times(d+1)(n-1)$.
We instead derive a system choosing a representation solely based on the even-order derivatives (\Cref{section:coefficients})  of the spline at the knots, the \emph{Knot Derivative System} (\Cref{sec:kdsystem}), with at most $\lfloor d/2\rfloor n$ unknowns; all spline coefficients then follow from these by explicit formulas.
This reduces the system size by a factor of about $(d+1)/\lfloor d/2\rfloor$, i.e.\ four for cubic and three for quintic splines, approaching two for large $d$, where we  show (\Cref{th:bandedness}) that the system is banded with bandwidth at most $3\lfloor d/2\rfloor+1$.
Further optimization in case of equidistant knots is shortly discussed in \Cref{sec:meth_equidistant}.

Note that the presented approach includes even-degree splines, though existence cannot be guaranteed for these (see \Cref{sec:ex_uq}), however we find that in practice the computation is still feasible which aligns with the literature \cite{vesely_algorithm_1977}.
We close this chapter by a short excursion on multidimensional spline variants (\Cref{sec:meth_multidim}).

\subsection{Knot Derivative Representation}\label{section:coefficients}
In the local power form, each of the $n-1$ pieces has $d+1$ coefficients.
We replace these coefficients by new variables, the even-order derivatives of the spline at the knots, and show that they explicitly determine every coefficient.
Throughout, we use the $\xi$-th derivative of the $i$-th piece:
\begin{equation}\label{eq:deriv}
s_i^{(\xi)}(x) = \sum_{l=\xi}^{d} \frac{l!}{(l-\xi)!} a_{i,l} (x - x_i)^{l-\xi}.
\end{equation}

\subsubsection{The Substitution Variables}\label{sec:substiution_vars}
We introduce the \emph{substitution variables} $D_{i,j}$ for the value of the even-order derivative of each polynomial pieces at their left end:
\begin{equation}
D_{i, j} \coloneqq s_i^{(2j)}(x_i), \qquad j=0,\dots,\lfloor d/2\rfloor.
\end{equation}
Evaluating \Cref{eq:deriv} at $x=x_i$ cancels most of the terms, leaving only the term with $l=\xi$, so each substitution variable fixes one even coefficient:
\begin{equation}\label{eq:even_coeff}
s_i^{(2j)}(x_i) = (2j)! \cdot a_{i, 2j} \implies a_{i, 2j} = \frac{D_{i, j}}{(2j)!}.
\end{equation}
Every even coefficient $a_{i,0},a_{i,2},\dots$ is thus given directly by a substitution variable.
The variables $D_{i,0}=y_i$ are known from the interpolation condition.
At the last knot, we set $D_{n,j}\coloneqq s_{n-1}^{(2j)}(x_n)$ for $j=0,...,\lfloor (d-1)/2\rfloor$ i.e. the value of the last polynomial evaluated at the boundary $x_n$.

\subsubsection{Backward Recursive Substitution} 
The odd coefficients follow from the continuity of the even-order derivatives at the inner knots
$s_i^{(2j)}(x_{i+1}) = s_{i+1}^{(2j)}(x_{i+1}) \eqqcolon D_{i+1,j}$.
We process these conditions from the highest order downward, because a higher order derivative has fewer coefficients:
\begin{enumerate}
\item \textbf{Base case:} the even coefficients $a_{i,2j}=D_{i,j}/(2j)!$ are known.
\item \textbf{Recursive step:} for $t=\lfloor (d-1)/2\rfloor$ down to $0$, the condition $s_i^{(2t)}(x_{i+1}) = D_{i+1,t}$ is a linear equation in $a_{i,2t},\dots,a_{i,d}$.
All of these except the odd coefficient $a_{i,2t+1}$ are known from the base case or from previous steps, so the equation determines $a_{i,2t+1}$.
\end{enumerate}
The scheme works for every degree $d$, because the substitution variables determine all coefficients of the spline, uniquely and through explicit formulas.
The following demonstrates this procedure for the classical case of a cubic spline (that is $d=3$).
\begin{example}[Cubic spline]
    For a cubic spline $s_i(x) = a_{i,3}(x-x_i)^3 + a_{i,2}(x-x_i)^2 + a_{i,1}(x-x_i) + a_{i,0}$.
    \begin{enumerate}
        \item \textbf{Even coefficients.} The substitution variables of orders $0$ and $2$ give
            \begin{align*}
                s^{(0)}_i(x_i) &= a_{i,0} \eqqcolon D_{i,0} = y_i, \\
                s^{(2)}_i(x_i) &= 2a_{i,2} \eqqcolon D_{i,1} \implies a_{i,2} = \frac{D_{i,1}}{2}.
            \end{align*}
        \item \textbf{Odd coefficients.} Continuity of the second derivative at $x_{i+1}$ gives
            \[
                s_i^{(2)}(x_{i+1}) = 6a_{i,3}h_i + 2a_{i,2} = D_{i+1, 1}
                \implies a_{i,3} = \frac{D_{i+1, 1} - D_{i, 1}}{6h_i},
            \]
            and continuity of the function itself, $s_i(x_{i+1}) = s_{i+1}(x_{i+1})=D_{i+1,0}$, then gives
            \[
                a_{i,1} = \frac{D_{i+1, 0} - D_{i, 0}}{h_i} - \frac{h_i}{6}\left(D_{i+1,1} + 2D_{i,1}\right).
            \]
    \end{enumerate}
    These are the classical formulas of the cubic spline in terms of its second derivatives \cite{ahlberg_theory_1967,wolberg_cubic_1988}.
\end{example}

\subsection{System Formation}\label{section:substiution_system}
The recursion of \Cref{section:coefficients} used the continuity conditions of even order $0,2,\dots$; it leaves the $D_{i,j}$ themselves undetermined.
Further, the interior conditions on the continuity of the odd order derivatives were not used yet, thus the remaining conditions are
\begin{equation}\label{eq:coupling_subst}
    s^{(2t+1)}_{i}(x_{i+1}) = s^{(2t+1)}_{i+1}(x_{i+1}), \qquad 0\leq t < \lfloor d/2 \rfloor, \quad i=1,\dots,n-2.
\end{equation}
Inserting the explicit coefficients turns \Cref{eq:coupling_subst} into linear equations in $D_{i,j}$ only.
Except for the boundary condition (discussed next), the system to solve and its unknowns is given by \Cref{eq:coupling_subst}.

\subsubsection{BC} \label{sec:meth_boundcond}
The $d-1$ remaining degrees of freedom (\Cref{corr:dof}) are fixed by prescribing derivatives at the end knots, $s_1^{(\xi)}(x_1)=\alpha_\xi$ for $\xi\in \Xi_1$ and $s_{n-1}^{(\xi)}(x_n)=\beta_\xi$ for $\xi\in \Xi_n$, with $\Xi_1,\Xi_n\subseteq\{1,\dots,d-1\}$ and $|\Xi_1|+|\Xi_n|=d-1$ for some $\alpha_\xi,\beta_\xi\in\mathbb{R}$.
This covers the natural and clamped BC of \Cref{tab:boundary_conditions} and arbitrary mixtures.
Note that due to the way the system is derived an \emph{even}-order condition $\xi=2j$ fixes a variable, $D_{1,j}=\alpha_\xi$ or $D_{n,j}=\beta_\xi$, which thus can be omitted from the system.
In contrast, an \emph{odd}-order condition adds one row, obtained by differentiating the explicit coefficients of $s_1$ or $s_{n-1}$.
For natural BC (and odd degree) which uses $\lceil d/2 \rceil, ..., d-1$, about half of the conditions are satisfied exactly, independently of computing the solution to the final linear system.

\subsubsection{The Knot Derivative System}\label{sec:kdsystem}
The unknowns are $D_{i,j}$, $j=1,\dots,\lfloor d/2 \rfloor$, $i=1,\dots,n$, except $D_{n,d/2}$ for even $d$, i.e., $\lfloor d/2 \rfloor n$ values for odd $d$, $\lfloor d/2 \rfloor n - 1$ for even $d$; \Cref{eq:coupling_subst} gives $\lfloor d/2\rfloor(n-2)$ equations and the $d-1$ BC (\Cref{sec:meth_boundcond}) give the rest ($\lfloor d/2\rfloor(n-2)+d-1
= \lfloor d/2\rfloor n + \big(d-2\lfloor d/2\rfloor\big) - 1
= \lfloor d/2\rfloor n - 1 + (d \bmod 2)$).
Thus we can now rewrite \Cref{eq:coupling_subst} as a linear system of equations together with additional rows for BC, this yields:
\begin{definition}[Knot Derivative System]\label{def:kdsystem} 
    We rewrite \Cref{eq:coupling_subst} as a matrix by sorting the substitution variables $D_{i,j}$ for $j=1,...\lfloor d/2 \rfloor$ as follows: first we order the variables by knots, i.e. $D_{i,\cdot}$ comes before $D_{i+1,\cdot}$ and the substitution variable per knot are ordered ascending, i.e. $D_{i,1},D_{i,2}, ..., D_{i,\lfloor d/2\rfloor}$.
    The BC for the odd-order BCs at the start (i.e. $x_1$) are prepended to the system in descending order (highest derivative first) and at the end knot (i.e. $x_n$) appended in ascending order (BC for the highest derivative comes last).
    We refer to the matrix created and sorted in this way as \emph{Knot Derivative System} (KD system).
    The KD system is of size $N\times N$ where $N=\lfloor d/2\rfloor(n-2)+L$ where $L$ is the number of odd order BC and $n$ the number of knots.
\end{definition}
Note that the system size is only affected by the number of odd-order BC as discussed in \Cref{sec:meth_boundcond}.
Further, the given system is sparse, in particular it is banded with bandwidth at most $b=3\lfloor d/2 \rfloor+1$ which we prove in the following.
We thus require to determine the dependencies of the spline coefficients in \Cref{eq:coupling_subst} with respect to the substitutions variables.
We already have seen in \Cref{sec:substiution_vars} that the even coefficients $a_{i,2j}$, $0\leq j \leq \lfloor d/2 \rfloor$ only depend on  the single substitution variable $D_{i,j}$.
For odd coefficients, the next lemma provides the answer:
\begin{lemma}\label{lemma:coeff_dep}
    The odd coefficients, $a_{i,2t+1}$, $0\leq t \leq \lfloor (d-1)/2 \rfloor$, depend only on the substitution variables $D_{i,j},D_{i+1,j}$ with $j\geq t$. 
\end{lemma}
\begin{proof}
The odd coefficient $a_{i,2t+1}$, $0\leq t \leq \lfloor (d-1)/2 \rfloor$ is determined by the equation
\begin{equation}
    s_i^{(2t)}(x_{i+1}) = D_{i+1,t} \label{eq:helper}
\end{equation}
The derivative $s_i^{(2t)}$ only contains coefficients $a_{i,l}$ with $l\geq 2t$ as the other vanish by taking the derivative.
Thus, \Cref{eq:helper} does not depend on $D_{i,j}$ with $j<t$, hence it depends on $D_{i,j}$ with $j\geq t$.
Further, as the process is recursive from highest to lowest, \Cref{eq:helper} only contains $D_{i+1,j}$ with $j\geq t$.
In summary, \Cref{eq:helper} depends on $D_{i,j},D_{i+1,j}$  with $j\geq t$.
\end{proof}
This in particular implies that every coefficient only depends on the substitution variable of the same and the following knot.
Now we need to determine the dependencies on all substitution variables in \Cref{eq:coupling_subst} which mainly follows from the previous lemma and enumerating:
\begin{lemma}\label{lemma:coupling_dep}
    For $0\leq t<\lfloor d/2\rfloor$, the $t$-th coupling condition (\Cref{eq:coupling_subst}) contains only the substitution variables $D_{i,j}$, $D_{i+1,j}$ and $D_{i+2,j}$ with $j\geq t$.
\end{lemma}
\begin{proof}
The derivative $s^{(2t+1)}_{i}(x_{i+1})$ only involves the coefficients $a_{i,l}$ with $l\geq 2t+1$. By \Cref{lemma:coeff_dep} and \Cref{eq:even_coeff}, these depend only on $D_{i,j}$ and $D_{i+1,j}$ with $j\geq t$.   
Likewise, $s^{(2t+1)}_{i+1}(x_{i+1})$ depends only on $D_{i+1,j}$ and $D_{i+2,j}$ with $j\geq t$. Hence, \Cref{eq:coupling_subst} contains only $D_{i,j}$, $D_{i+1,j}$ and $D_{i+2,j}$ with $j\geq t$.
\end{proof}
The previous lemma considers the dependency for one of the coupling conditions, now we can address how the whole set of equations affects the bandwidth of the linear system as given by the theoretical main result of this section:
\begin{theorem}\label{th:bandedness}
    The KD Spline system for $n,d\geq 4$ is banded with a bandwidth at most $b=3\lfloor d/2\rfloor+1$.
\end{theorem}
\begin{proof}
    We show this in three steps: first the bandwidth of the rows of a single knot $i$, then that the bandwidth is not affected by the additional rows on the other knots and  finally we show that the BC do not affect the bandwidth either.\\\\
    \emph{Step 1:} For each $0\leq t < \lfloor d/2 \rfloor$ there is a coupling condition (i.e. from \Cref{eq:coupling_subst}) on the same knot $i$.
    By \Cref{lemma:coupling_dep} the $t$-th coupling condition only contains the variables $D_{i,j},D_{i+1,j}$ and $D_{i+2,j}$ for $j\geq t$.
    For $t=0$ these are at most $\lfloor d/2 \rfloor$ variables per knot as $j\geq t=0$ for a total width of $3 \lfloor d/2 \rfloor$ variables.
    Note that for $t>0$, the first $t$ ($t-1$ if you do not count $D_{\cdot,0}$) substitution variables are omitted, i.e. for $t=1$ this drops only $D_{\cdot,0}$.
    Thus the rows w.r.t. $t=0$ and $t=1$ (the latter is directly below the former in the system) are of the same size, thus this widens the bandwidth by $1$ to at most $b=3\lfloor d/2 \rfloor +1$. 
    All other rows for $t>1$ are also stacked directly below, but each omitting the first $t-1$ substitution variables of the system thus not affecting the bandwidth.\\\\
    \emph{Step 2:} The first row for $t=0$ but $i+1$ is not dependent on $D_{i,1},...,D_{i,\lfloor d/2 \rfloor}$ which are $\lfloor d/2 \rfloor$ columns which is also the number of rows in Step 1 so the bandwidth does not change.\\\\
    \emph{Step 3a ($x_1$):} The rows of the conditions at $x_1$ and $x_n$ are the first and the last rows of the system, at most $\lfloor d/2\rfloor$ many at each knot (only for each odd order derivative) and there are only $\lfloor d/2\rfloor$ odd orders below $d$.
    By Steps 1 and 2, all coupling rows lie within a band of $3\lfloor d/2\rfloor+1$ diagonals, so a BC row does not affect the bandwidth if it reaches neither further below nor further above the diagonal than some coupling row.
    An odd-order boundary condition $\xi=2t+1\in\Xi_1$ at $x_1$ is given by $s_1^{(\xi)}(x_1)=\alpha_\xi$, and by \Cref{lemma:coeff_dep}, $s_1^{(\xi)}(x_1)$ only depends on $D_{1,j}$ and $D_{2,j}$ with $j\geq t$ (as $\alpha_\xi$ is a scalar).
    We compare its row with the first coupling row ($i=1$, $t=0$), which by \Cref{lemma:coupling_dep} contains the variables of $D_{1,\cdot}$, $D_{2,\cdot}$ and $D_{3,\cdot}$, i.e. it starts in the first column (the first variable of $D_{1,\cdot}$, or of $D_{2,\cdot}$ if all of $D_{1,\cdot}$ are fixed by BCs) and ends $\lfloor d/2\rfloor$ columns after the last variable of $D_{2,\cdot}$ (as $x_3$ is an inner knot for $n\geq 4$).
    The BC row lies above the first coupling row, but at most $\lfloor d/2\rfloor$ rows above it, and its last entry lies at least $\lfloor d/2\rfloor$ columns to the left of the last entry of the first coupling row; hence it does not reach further above the diagonal.
    Further, the BC row lies above the first coupling row and cannot start left of the first column, hence it does not reach further below the diagonal either.
    Note that this holds for any order of the BCs at $x_1$.\\\\
    \emph{Step 3b ($x_n$):} Similarly, an odd-order boundary condition $\xi=2t+1\in\Xi_n$ is given by $s_{n-1}^{(\xi)}(x_n)=\beta_\xi$, which by \Cref{lemma:coeff_dep} only depends on $D_{n-1,j}$ and $D_{n,j}$ with $j\geq t$.
    Above the diagonal, we compare with the coupling row $i=n-2$, $t=0$: by \Cref{lemma:coupling_dep} it contains all variables of $D_{n-1,\cdot}$ and $D_{n,\cdot}$ and hence reaches the last column, thus the BC row does not reach further above the diagonal.    
    Below the diagonal, we compare with the coupling row $i=n-2$ for the same $t$ (note $t<\lfloor d/2\rfloor$ as $\xi\leq d-1$). As $D_{\cdot,0}$ is known, by \Cref{lemma:coupling_dep} this row starts at $D_{n-2,\max(t,1)}$, while the BC row starts at $D_{n-1,\max(t,1)}$, i.e. exactly $\lfloor d/2\rfloor$ columns further right (as $x_{n-2}$ is an inner knot for $n\geq 4$).
    The coupling row is followed by the $\lfloor d/2\rfloor-t-1$ remaining coupling rows of $i=n-2$, and since the BCs at $x_n$ are appended in ascending order, the BC for $\xi=2t+1$ is at most the $(t+1)$-th of them.
    Hence the BC row lies at most $\lfloor d/2\rfloor-t-1+t+1=\lfloor d/2\rfloor$ rows below the coupling row and thus does not reach further below the diagonal.
\end{proof}
Note that the order of the BCs at $x_n$ matters -- this is because the coupling conditions drop variables from the left (this is precisely \Cref{lemma:coupling_dep}) forming a ``staircase'' structure which is not the case for the variables on the right thus not an issue for the BCs at $x_1$ which ``reach out to the right''.
Further we write ``at most'' in \Cref{th:bandedness} to be more precise for even $d$, for odd degree this bandwidth is exact, further we use the restriction for $d\geq 4$ in \Cref{th:bandedness} to allow $t\geq 1$ without considering the special cases $d=2,3$  which are well-known to provide bi/tri-diagonal systems.
Solving a banded system of size $N\times N$ ($N$ depends on $n,d$) with bandwidth $b$ is in $\mathcal{O}(Nb^2)$ (\cite[Thm.~4.3.1, Thm.~4.3.2]{golub_matrix_2013}), therefore solving the KD system is in $\mathcal{O}(nd^3)$.
With the solutions for the substitution variables, the coefficients follow directly from the explicit formulas derived in \Cref{section:coefficients}.
Note that in contrast the spline collocation matrix is $(n+d-1)\times (n+d-1)$ with bandwidth $b=2d+1$ (for both see \citet{de_boor_practical_2001}) and thus solving the system is asymptotically slightly more efficient by being in $\mathcal{O}(nd^2)$.
The restriction $n\geq 4$ is required for proving the bandwidth, for a short discussion on further restrictions of the number of knots see \Cref{sec:min_num_knots}.

\subsection{Which Conditions Hold by Construction}\label{sec:meth_construction}
Any numerical floating-point routine for solving linear systems will yield imperfect solutions and the choice of how the system is derived 
decides which conditions hold by construction (see \Cref{tab:by_construction}).
In B-spline coordinates, smoothness is built into the basis, so every error of the solve appears in the interpolation and BC; when the system is ill-conditioned, the spline stops interpolating but will always yield a continuous representation.
Using the KD system, interpolation and all even-order conditions hold by construction and only the odd-order conditions are solved for; here an inaccurate solution therefore produces jumps in odd-order derivatives, but never a spline that misses the data at the knots; between the knots, the spline can still be inaccurate (\Cref{sec:emp_accuracy}).

\begin{table}[t]
    \centering
    \begin{tabular}{lcc}
        \toprule
        \textbf{Condition} & \textbf{B-spline coordinates} & \textbf{Knot-derivative coordinates} \\
        \midrule
        Interpolation $S_d(x_i)=y_i$ & solve & construction \\
        Continuity, even orders & construction & construction$^{*}$ \\
        Continuity, odd orders & construction & solve \\
        BC, even orders & solve & construction \\
        BC, odd orders & solve & solve \\
        \bottomrule
    \end{tabular}
    \caption{Conditions of \Cref{def:d_spline} that hold by construction versus only up to the accuracy of the linear solve. $^{*}$Up to rounding in the explicit recursion of \Cref{section:coefficients}.}
    \label{tab:by_construction}
\end{table}

\subsection{Equidistant Knots}\label{sec:meth_equidistant}
For equidistant knots, $h_i=h$, the lower-order variables can be eliminated so that only the highest one, $D_{i,\lfloor d/2 \rfloor}=s^{(d-1)}(x_i)$, remains.
Whilst this reduces the systems size, we found that re-substitution and solving the system is significantly less stable - thus we omit this alternative, leaving it for future work and treat the equidistant case equal to the non-equidistant one.  
A similar approach derived using divided differences is discussed in \citep[4.1.5]{ahlberg_theory_1967}.

\subsection{Multidimensional Splines} \label{sec:meth_multidim}
Multidimensional extensions of splines have been studied extensively (see, e.g., \cite{spath_two_1993}).
Our library supports two of them that follow directly from the one-dimensional construction:
\begin{enumerate}
    \item \textbf{One-to-$p$ (parametric curves).} Given parameter values $\tau_1<\dots<\tau_n$ and points $y_1,\dots,y_n\in\mathbb{R}^p$, we seek $S_d:\mathbb{R}\to\mathbb{R}^p$ with $S_d(\tau_i)=y_i$.
    We construct one spline $S_{d,r}$ per coordinate with $S_{d,r}(\tau_i)=y_{i,r}$, where $y_{i,r}$ is the $r$-th entry of $y_i$.
    All coordinates share the knots and the boundary orders $\Xi_1,\Xi_n$, so the knot-derivative matrix can be factorized once and used for all $p$ right-hand sides.
    \item \textbf{$p$-to-one (additive models).} Given points $x_1,\dots,x_n\in\mathbb{R}^p$ and values $y_1,\dots,y_n\in\mathbb{R}$, we seek $S_d:\mathbb{R}^p\to\mathbb{R}$ of the additive form $S_d(z)=\sum_{r=1}^p w_r S_{d,r}(z_r)$, where $z_r$ is the $r$-th coordinate of $z\in\mathbb{R}^p$, each $S_{d,r}$ is a one-dimensional $d$-degree spline and $w_1,\dots,w_p$ weights.
\end{enumerate}

\section{Software \& Implementation}\label{sec:implementation}
We provide our method as the Python package \texttt{kdsplines}.
The code is available at \url{github.com/Felix-St/kdsplines} under the BSD 3-Clause license and installs with \texttt{pip}.
Details of the architecture and scope of implementations are discussed next, after which we close with a discussion of additionally implemented improvements for numerical stability.

\begin{figure}[b]
\centering
\definecolor{kdBlue}{HTML}{1F5FA8}
\definecolor{bsRed}{HTML}{C62828}
\footnotesize
\begin{tikzpicture}[
    x=1cm, y=1cm,
    every node/.style={align=center, inner sep=3pt},
    flow/.style={-{Stealth[length=1.8mm]}, draw=black!70, semithick},
    lbl/.style={font=\scriptsize\ttfamily, text=black!75, fill=white, inner sep=1pt},
    box/.style={rounded corners=2pt, anchor=north, text width=#1cm-6pt, minimum height=8mm},
    gray/.style={box=#1, draw=black!60, fill=black!4},
    bs/.style={box=#1, draw=bsRed, fill=bsRed!7},
    kd/.style={box=#1, draw=kdBlue, fill=kdBlue!7},
    be/.style={rounded corners=2pt, draw=kdBlue!60, fill=white, text width=2.6cm-6pt, minimum height=5mm},
  ]

  \node[gray=13.2] (api) at (5.0,0) {\texttt{kdsplines.interpolate(x, y, degree, bc, method, backend)}};
  \node[chamfered rectangle, chamfered rectangle xsep=2mm, draw=black!60, fill=black!4, anchor=north,
        minimum height=7mm] (sel) at (2.0,-1.25)
    {\texttt{method="kd+ir"}\\ (one of \texttt{"kd+ir"}, \texttt{"kd"}, \texttt{"bspline+ir"}, \texttt{"scipy"})};

  \node[bs=3.2] (b) at (0,-2.75)   {\textbf{B-spline collocation}\\ bandwidth $2d+1$};
  \node[kd=3.8] (k) at (3.7,-2.75) {\textbf{Knot-derivative (ours)}\\ bandwidth $3\lfloor d/2\rfloor+1$};
  \node[gray=2.8, minimum height=21.5mm] (e) at (10.2,-2.75) {\textbf{Exact reference}\\ FLINT rationals};

  \node[gray=7.2, fill=white] (solve) at (2.0,-4.05)
    {\textbf{Shared solver} (LAPACK \texttt{dgbtf2})\\ equilibration $\rightarrow$ banded LU $\rightarrow$ 2 refinement steps};

  \draw[kdBlue!70, dashed, rounded corners=3pt] (5.8,-2.75) rectangle (8.6,-4.38);
  \node[font=\scriptsize\bfseries, text=kdBlue, anchor=north] at (7.2,-2.8) {KD backends};
  \node[be, anchor=north, draw=kdBlue, line width=0.7pt] at (7.2,-3.18) {\textbf{C}};
  \node[be, anchor=north] at (7.2,-3.77) {\textbf{Python}};
  \draw[kdBlue!70, dashed] (k.east) -- ++(0.2,0);

  \coordinate (top) at (0,-5.5);
  \draw[draw=black!60, fill=black!4, rounded corners=2pt] (-1.6,-5.5) rectangle (11.6,-6.45);
  \draw[black!60] (1.7,-5.5) -- (1.7,-6.45);
  \node at (0.05,-5.975) {\texttt{BSpline} (SciPy)\\ de Boor evaluation};
  \node at (6.65,-5.975) {\texttt{KDSpline}\\ piecewise power form, Horner evaluation};

  \draw[flow] (api.south -| sel.north) -- (sel.north);
  \draw[flow] (api.south -| e.north) -- node[lbl] {method="exact"} (e.north);
  \draw[flow] (sel.south -| b.north) -- node[lbl] {"bspline+ir", "scipy"} (b.north);
  \draw[flow] (sel.south -| k.north) -- node[lbl] {"kd+ir", "kd"} (k.north);
  \draw[flow] (b.south) -- (b.south |- solve.north);
  \draw[flow] (k.south) -- (k.south |- solve.north);
  \draw[flow] (b.south |- solve.south) -- (b.south |- top);
  \draw[flow] (k.south |- solve.south) -- (k.south |- top);
  \draw[flow] (e.south) -- (e.south |- top);
\end{tikzpicture}
\caption{Architecture of \texttt{kdsplines}.}
\label{fig:architecture}
\end{figure}

\subsection{Package Overview: kdsplines}
The core of the package is the implementation of the logic regarding the creation of the KD system and the formulas for the polynomial power coefficients as detailed in \Cref{section:coefficients} and \Cref{section:substiution_system}.
On top of this core functionality, we implement improvements for numerical stability (see \Cref{sec:numerics_impl}).
Additionally, we provide two supporting implementations: one is the so-called exact reference splines computed with rational arithmetic (using \cite{team_flint_2026}) which is key to our empirical evaluations in \Cref{sec:experiments} and the other is the same B-spline collocation approach as provided by SciPy which allows to perform ablations regarding the additional numerical tools (discussed in \Cref{sec:numerics_impl}) we also use in our KD system.
The main program is written in Python but for our KD system implementation we utilize an optional backend written in C for efficiency.
An overview of the structural architecture is given in \Cref{fig:architecture}.

\subsection{Numerical Improvements \& Solver Details}\label{sec:numerics_impl}
The solver used for our banded KD system is  the algorithm of LAPACK's \texttt{dgbtf2}, a banded LU factorization with partial pivoting.
Further, we deploy two numerical tools to improve stability: one is \emph{equilibration} applied before solving and the other is \emph{iterative refinement} to improve the computed solution.

\paragraph{Equilibration} First, the rows and then the columns of $\mathbf{A}$ are scaled by powers of two to approximately unit maximum norm, as LAPACK's \texttt{dgbequb} does for banded matrices.
This \emph{equilibration} introduces no rounding errors, and it removes the dependence on the units of the abscissae, which enter $\mathbf{A}$ through powers of the spacings $h_i$.
The scaled matrix is factorized, and the column scaling is undone in the solution.

\paragraph{Iterative Refinement} 
Introduced by \citet[p.~121]{wilkinson_rounding_1963}, the idea of iterative refinement is to repeatedly re-solve a linear system based on the residual from the previous iteration. 
In particular, we find it quite effective for the linear systems considered in this work (see \Cref{sec:experiments}).
More precisely, the procedure is as follows:
For the $q$-th iteration of iterative refinement, given a linear system as $\mathbf{A}\mathbf{x}=\mathbf{b}$ we compute the residual after solving the initial system as $\mathbf{r}_q=\mathbf{b}-\mathbf{A}\mathbf{x}_q$ to determine a correction by solving $\mathbf{A}\mathbf{c}_q=\mathbf{r}_q$ and add the correction to the initial solution as $\mathbf{x}_{q+1}=\mathbf{x}_q + \mathbf{c}_q$ which is now the updated solution.
We choose the number of iterations heuristically as $q=2$.


\section{Experimental Evaluation}\label{sec:experiments}
We measure the \emph{numerical} error of all methods, that is, the distance between a computed spline and the reference spline of the same inputs.
Our experiments answer the following questions:
(1) How do all methods rank, including \matlab and \maple (\Cref{sec:emp_ranking})?
(2) When is B-spline collocation still the better choice (\Cref{sec:emp_which})?
(3) How accurate are the methods as the degree grows (\Cref{sec:emp_accuracy})?
(4) Does their accuracy depend on the units of the abscissae, and does this matter for real data (\Cref{sec:emp_units,sec:emp_timestamps})?
(5) Where does our method reach its limits (\Cref{sec:emp_limits})?
(6) Does our method also work for even degrees (\Cref{sec:emp_even})?
(7) What does it cost (\Cref{sec:emp_units})?

\subsection{Setup}\label{sec:emp_setup}
\paragraph{Reference.}
To measure accuracy, we need the spline that would be computed without any rounding errors.
We compute it with FLINT \cite{team_flint_2026}, a C library for exact arithmetic.
Here, every number is represented as a fraction of integers, so the equations can be solved exactly.
Therefore, the difference between a method and the reference spline consists only of the rounding errors of that method.
In exact arithmetic using FLINT, B-spline collocation and knot-derivative coordinates yield the exact same spline, which we call the \emph{reference spline}.
We confirmed this on 152 test problems, where the piecewise polynomials of both formulations are identical.

\paragraph{Cost of exact computation.}
Exact computation serves only as a reference, because its cost grows roughly cubically in $n$.
For example, for $n=2000$ at $d=5$, the computation of the reference spline takes 120\,s, while our method takes 0.4\,ms.
Methods in double precision are therefore necessary, especially when splines are fitted repeatedly.

\paragraph{Problems.}
The accuracy of a method depends on the knots $x_i$, the data $y_i$, the BC, and the degree.
All test problems use knots on $[0,2\pi]$, natural or clamped BC, and odd degrees $d=3,5,\dots,25$, for which the spline exists and is unique (\Cref{sec:ex_uq}).
We distinguish \emph{smooth data}, sampled from smooth functions, and \emph{rough data}, such as noisy or random values.
We draw $10^4$ problems at random, 5000 with smooth and 5000 with rough data, with 14 to 80 knots in five distributions and ten kinds of data.
We then remove the problems whose reference spline exceeds the data by more than a factor of $10^3$, because such \emph{explosive} splines are useless in practice (\Cref{sec:emp_even}).
The remaining 8763 problems form our test set, the \emph{random set}, and \Cref{app:randomset} lists how many problems of each category remain.

\paragraph{Methods.}
We compare six methods.
\begin{itemize}
    \item \textbf{SciPy}: \texttt{make\_interp\_spline} of SciPy~1.18.1, the de facto standard for B-spline collocation of arbitrary degree.
    It solves the collocation system by banded LU with partial pivoting, without equilibration or refinement.
    \item \textbf{B-spline + IR}: SciPy's system solved with equilibration, banded LU with partial pivoting, and two steps of iterative refinement.
    Without equilibration and refinement, our reimplementation reproduces SciPy's coefficients exactly.
    \item \textbf{KD (ours)}: knot-derivative coordinates, solved by banded LU with partial pivoting, without equilibration or refinement.
    \item \textbf{KD+IR (ours)}: knot-derivative coordinates, solved with the same solver as B-spline + IR.
    \item \textbf{\matlab}: \texttt{spapi} \cite{mathworks_spapi}, which imposes BC of arbitrary degree by repeating knots. This supports clamped but not natural BC.
    \item \textbf{\maple}: the symbolic \texttt{CurveFitting[Spline]}, which accepts general end conditions and which we run with 17 decimal digits for a fair comparison to double precision, and the numeric \texttt{ArrayInterpolation}, which computes in double precision but accepts only natural BC.
    On each problem, we take the better result of the two.
\end{itemize}
The first four methods compute natively in double precision.
\matlab and \maple are closed source and less accurate than the other methods, so we include them only in the overall ranking (\Cref{sec:emp_ranking}) and report details in \Cref{app:commercial}.

For the evaluation, a method has \emph{no result} on a problem if it cannot impose the BC, raises an error, does not return, or exceeds the computational budget.
This budget is 10\,s per spline, which is more than the exact solve needs on any problem of the random set (at most 8.5\,s).
This happens mainly for \matlab, which cannot impose natural BC, and for \maple, which exceeds the budget on larger problems.

\paragraph{Metrics.}
We measure the distance between a computed spline $\hat S$ and the reference spline $S_r$ by the relative maximum error (RME)
\begin{equation*}
    \frac{\max_{x\in X}|\hat S^{(\xi)}(x)-S_r^{(\xi)}(x)|}{\max_{x\in X}|S_r^{(\xi)}(x)|}.
\end{equation*}
Here, $X$ consists of 201 equally spaced points on $[x_1,x_n]$.
We report this error for the values ($\xi=0$) and for the derivatives ($\xi=1,\dots,d-1$).

The second metric is the \emph{inherent sensitivity} of a problem, that is, how much the spline changes when its inputs change slightly.
Double precision stores every input with a relative accuracy of about $u\approx10^{-16}$.
We therefore perturb the data and the boundary values by relative amounts $u$ and take the largest relative change of the reference spline over three perturbations.
If the error of a method is not larger than the inherent sensitivity, the method is as accurate as the problem requires; more accuracy would be lost anyway when the inputs are rounded to double precision.

\begin{figure}[t]
    \centering
    \includegraphics[width=0.85\textwidth]{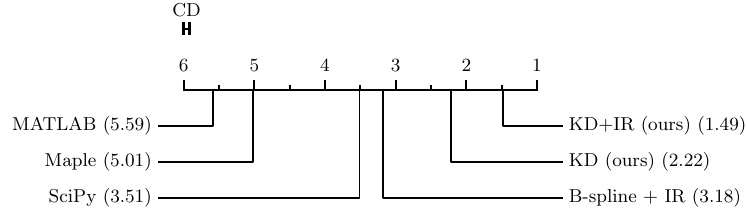}
    \caption{Critical difference diagram of the six methods on all problems of the random set.
    Each method is placed at its mean rank by relative maximum error.
    Two methods differ significantly if their mean ranks differ by more than the critical difference (Friedman test with Nemenyi post-hoc test, $\alpha=0.05$).}
    \label{fig:ranking}
\end{figure}

\begin{figure}[b]
    \centering
    \includegraphics[width=0.85\textwidth]{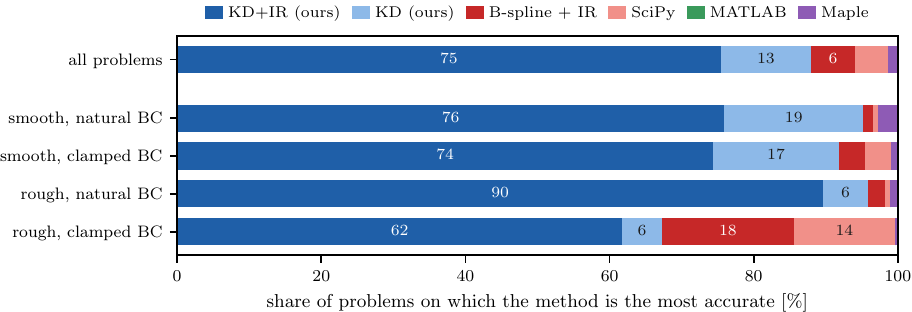}
    \caption{Share of the problems of the random set on which each method is the most accurate, for all problems and by data and BC.
    Ties count for the method listed first; \matlab is never the most accurate method.}
    \label{fig:which}
\end{figure}

\subsection{Overall Ranking}\label{sec:emp_ranking}
In our main experiment, we run all six methods on the random set and rank them by their RME with Autorank \cite{herbold_autorank_2020}.
A method with no result ranks last.
\Cref{fig:ranking} shows the mean ranks in a critical difference diagram.
\Cref{fig:which} then shows in which setting each method is the most accurate.

\paragraph{KD+IR ranks first.}
KD+IR has the best mean rank, followed by KD, B-spline + IR, SciPy, \maple, and \matlab, and all differences are significant.
KD+IR is the most accurate method on 75\,\% of the problems, and KD+IR or KD on 88\,\%.
KD+IR ranks first and KD second for every BC, kind of data, degree, and knot distribution (\Cref{app:ranking}).

\paragraph{B-spline collocation competes only in one setting.}\label{sec:emp_which}
For smooth data and for rough data with natural BC, KD+IR is the most accurate method on 74 to 90\,\% of the problems (\Cref{fig:which}).
For rough data with clamped BC, the B-spline methods are the most accurate on 32\,\% of the problems.
This is the weakest setting of our method, but KD+IR is still the most accurate on 62\,\%.

\paragraph{\matlab and \maple rank last.}
The main reason is that they have no result on many problems.
\matlab cannot impose natural BC, and \maple exceeds the budget on larger problems.
Where they return a result, they are less accurate than KD+IR on most problems (\Cref{app:commercial}).
\matlab is never the most accurate method.

\begin{figure}[t]
    \centering
    \includegraphics[width=\textwidth]{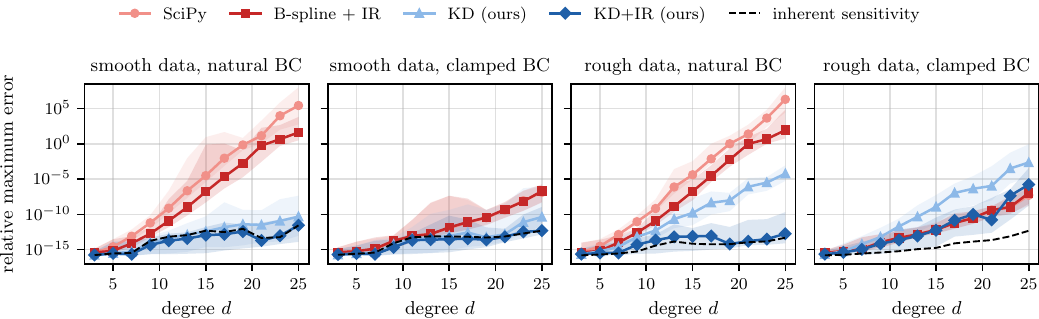}
    \caption{Relative maximum error against the degree on the random set.
    Median over the random set for each degree (solid line) with 25th and 75th percentiles (shaded) and the inherent sensitivity (dashed).}
    \label{fig:acc_values}
\end{figure}

\begin{figure}[b]
    \centering
    \includegraphics[width=\textwidth]{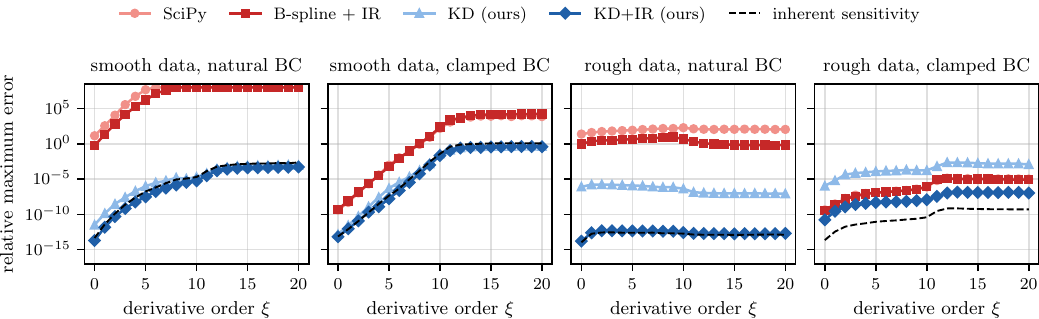}
    \caption{Relative maximum error (capped at $10^8$) of derivative order $\xi$ at $d=21$ on the random set.}
    \label{fig:acc_derivs}
\end{figure}

\subsection{Accuracy per Degree}\label{sec:emp_accuracy}
The ranking shows which method is more accurate, but not by how much.
We therefore follow the error over the degree on the random set.
\Cref{fig:acc_values} shows the relative maximum error of the four methods in double precision, and \Cref{fig:acc_derivs} the error of every derivative order at $d=21$.
The dashed line is the inherent sensitivity. 
A method on this line is as accurate as double precision allows.

\paragraph{B-spline collocation loses accuracy with the degree.}
With natural BC, the error of SciPy grows by about one decimal digit per degree, for smooth and for rough data, and even faster in the derivatives (\Cref{fig:acc_derivs}).
At high degree, its spline no longer passes through the data (\Cref{fig:vis_abstract}), as described in \Cref{sec:meth_construction}.
With clamped BC, both B-spline methods lose accuracy more slowly, but still move away from the inherent sensitivity.

\paragraph{KD+IR stays at the inherent sensitivity.}
KD+IR do not show this loss.
For smooth data, it follows the inherent sensitivity up to $d=25$, with natural and with clamped BC, for every derivative order.
The inherent sensitivity itself grows with the derivative order, so no method can compute the highest derivatives accurately.
For rough data with natural BC, it stays close to the inherent sensitivity as well, but only because of the IR.
Without it, KD loses about eight more digits at $d=25$, while IR gains at most a few digits in the other settings.
For rough data, the error is almost the same for all derivative orders, so the derivatives lose no more accuracy than the values.
The exception is rough data with clamped BC, where KD+IR also moves away from the inherent sensitivity. 
This is the only setting in which a B-spline method has a lower median RME than KD+IR. 
It happens mainly for noise-like data, such as noisy signals, Brownian paths, and random values, and agrees with \Cref{fig:which}.

\paragraph{Even higher spline degrees.}
The trend in \Cref{fig:acc_values} continues for higher spline degrees, as can be seen in \Cref{fig:limits} (\Cref{app:limits}).
Up to $d=51$, SciPy and B-spline + IR keep losing about one digit per degree with natural BC, and KD+IR remains the most accurate method except for rough data with clamped BC. 

\begin{figure}[t]
    \centering
    \includegraphics[width=\textwidth]{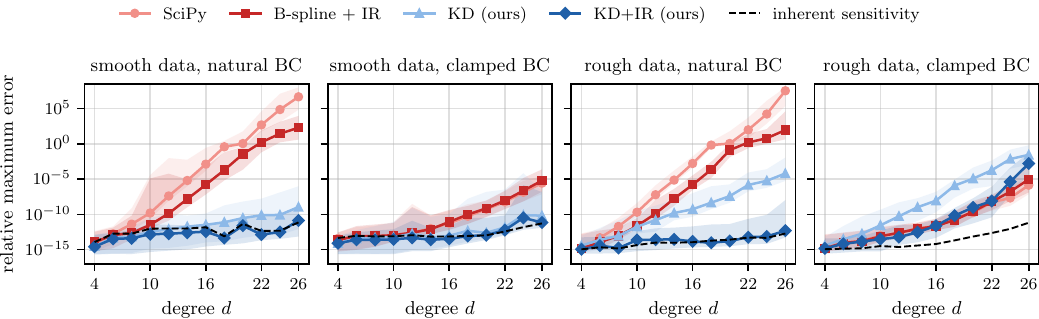}
    \caption{Relative maximum error of the random set at the next even degree $d+1$, non-explosive cases only.
    Lines show the median, bands the interquartile range.}
    \label{fig:even_degree}
\end{figure}

\paragraph{Even Degree splines.}\label{sec:emp_even}
For even degree, existence is not guaranteed (\Cref{sec:ex_uq}), so the system can be singular.
To test whether this happens in practice, we consider every problem of the random set again at the next even degree, $d+1=4,6,\dots,26$. 
The $d-1$ conditions cannot be split equally, so we choose that the left boundary receives one more than the right (\Cref{tab:boundary_conditions}).
In exact arithmetic using FLINT, none of the 8763 systems is singular.
However, 7.5\,\% of the reference splines are explosive (they exceed the data by more than a factor of $10^3$), so they are not considered in \Cref{fig:even_degree}.

For smooth data and for rough data with natural BC, KD+IR stays at the inherent sensitivity up to $d=26$, while SciPy loses about one decimal digit per degree with natural BC.
With rough data and clamped BC, KD+IR is less accurate than SciPy and B-spline+IR from about $d=18$, as at odd degree (\Cref{sec:emp_which}). 

\subsection{Knot Spacing and Runtime Performance}\label{sec:emp_units}
Many applications store time stamps in fine units, such as nanoseconds or microseconds.
In such cases, the knot spacing $h$ can become very large.
In B-spline collocation, this seems to influence the RME of the computed spline.
We test whether this happens with seven public datasets, each in the unit in which it is stored (\Cref{tab:series}).
These are the daily 10-year Treasury yield from FRED in nanoseconds and in seconds \cite{fred_dgs10}, hourly Bitcoin prices from Binance in milliseconds \cite{binance_klines}, hourly temperatures from Open-Meteo in seconds \cite{open_meteo,hersbach_era5_2020}, drone positions from the EuRoC data set in nanoseconds \cite{burri_euroc_2016}, and two altitude signals from a PX4 flight log in microseconds \cite{px4_ulog,px4_log}.
We fit a quintic spline with natural BC to each whole series, as such splines.
For SciPy, we also fit it with the time rescaled to unit spacing.

\begin{figure}[t]
    \centering
    \includegraphics[width=0.95\textwidth]{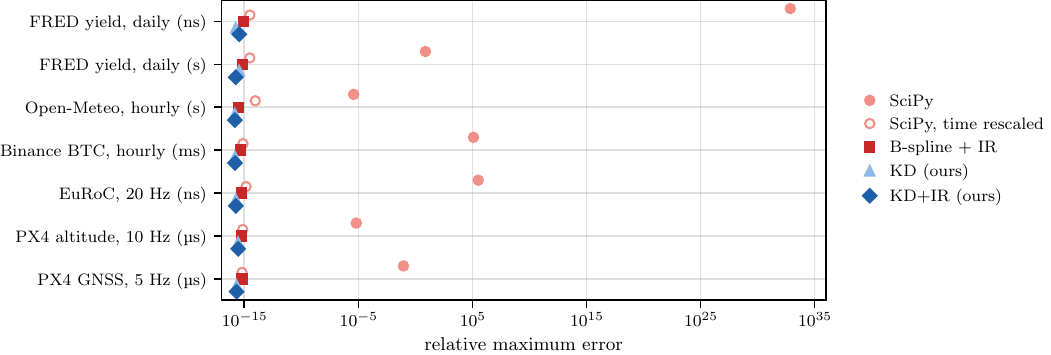}
    \caption{Quintic splines with natural BC of public time series, with the time in the unit in which it is stored.
    SciPy, time rescaled: the same fit after scaling the time to unit spacing.}
    \label{fig:units}
\end{figure}

\paragraph{Only SciPy strongly depends on the units.}\label{sec:emp_timestamps}
With the time as stored, SciPy loses orders of magnitudes in RME on every series, without any warning (\Cref{fig:units}). To the best of our knowledge, the documentation of \texttt{make\_interp\_spline} does not mention this, so users have no reason to rescale the time and may use wrong splines without noticing, while our method does not require such preprocessing.
With the time rescaled, SciPy is accurate again, so the unit seems to cause these inaccuracies.
Even SciPy's cubic spline has an RME of about $10^{9}$ for the FRED series in nanoseconds (\Cref{fig:units_cubic}). 
B-spline + IR, KD, and KD+IR does not show such a dependency to the scale of the knot spacing. Our methods, KD and KD+IR perform best on all of these tests.

For B-spline collocation and for our method, the system has a size and bandwidth that depend only on $n$ and $d$ (\Cref{sec:kdsystem}), so the computation time does not depend on the data, the knots, or the BC.
We therefore use $\sin$ data on equidistant knots with natural BC, for $n$ up to $10^4$.
We compare SciPy with the C backend of KD+IR, both called from Python, on one performance core of an Intel Core Ultra~9 285K.

\begin{figure}[t]
    \centering
    \includegraphics[width=\textwidth]{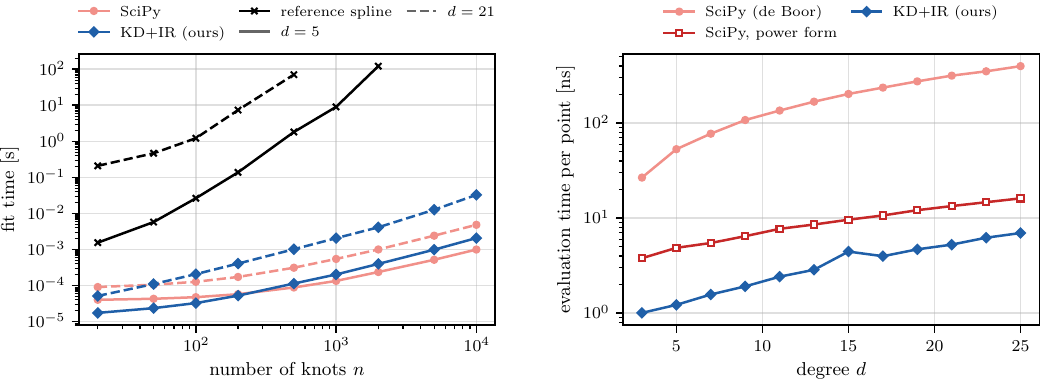}
    \caption{Left: fit time against the number of knots for each method and fixed degrees.
    Right: evaluation time per point against the degree ($n=200$), without the one-time conversion of SciPy's B-spline to the power form. }
    \label{fig:runtime}
\end{figure}

\paragraph{Fit.}
KD+IR fits faster than SciPy for few knots, up to about $n=200$ at $d=5$ and $n=50$ at $d=21$ (\Cref{fig:runtime}, left).
For $n=10^4$, it is 2 times slower at $d=5$ and 7 times slower at $d=21$, as expected from the cost of $\mathcal{O}(nd^3)$ against $\mathcal{O}(nd^2)$ (\Cref{sec:kdsystem}).  
In addition to the solve, KD+IR contains two iterative refinement steps, which take about a quarter of its fit time. 
The reference spline is several orders of magnitude slower than both, for example 120\,s for $n=2000$ at $d=5$. Therefore, realistically it cannot be used in many applications. 

\paragraph{Evaluation.}
Our method returns the spline in the local power form, so the evaluation of the spline at each point costs $\mathcal{O}(d)$ operations with Horner's scheme.
SciPy returns a B-spline and evaluates it with de Boor's algorithm, which costs $\mathcal{O}(d^2)$ operations per point.
At $d=21$, this takes 316\,ns per point, while our Horner scheme takes 5\,ns (\Cref{fig:runtime}, right).
The number of knots does not influence the evaluation time.

SciPy can also use Horner's scheme, which takes only 13\,ns per point at $d=21$, but only after converting the B-spline to the local power form via scipy's \texttt{PPoly.from\_spline}.
This conversion is done once per spline, but it costs $\mathcal{O}(nd^3)$ operations, because it evaluates all $d+1$ derivatives at every knot.
At $d=21$, this conversion takes 4 times as long as KD+IR's whole fit for $n=200$ and 2 times as long for $n=10^4$.

\section{Conclusion}\label{sec:discussion}\label{sec:conclusion}
This work introduces the Knot Derivative (KD) representation as an alternative to the classical B-spline collocation approach.
Whilst the KD approach is common for cubic splines it has not been developed for arbitrary degrees.
We theoretically derive the KD system used to compute splines in this representation for arbitrary degrees.
The KD system is of size $N\times N$ where $N=\lfloor d/2\rfloor(n-2)+L$ where $L$ is the number of odd order BC and $n$ the number of knots, further we prove that it is a banded system with bandwidth at most $3\lfloor d/2\rfloor + 1$.

Empirically, we demonstrate several favorable properties of the KD representation over the de facto standard of B-spline collocation as implemented in state-of-the-art libraries such as SciPy.
In particular, splines computed in the KD representation are closer to the exact reference computed in rational arithmetic in the majority of all test problems and attain the best mean rank across all.

\subsection{Limitations \& Future Work}\label{sec:disc_limits}
The focus of this work is on derivative boundary conditions (see \Cref{def:DBC}). Other types such as periodic or not-a-knot conditions are not yet supported. However, the chosen KD representation can be extended to those conditions, but a substantial analysis of empirical and theoretical properties would be necessary.
At a very high degree of the spline, KD+IR moves away from the inherent sensitivity. The same phenomenon is present for an increasing number of knots and clamped BC (\Cref{sec:emp_limits}). More refinement steps do not mitigate this effect. We therefore suggest a stopping rule based on the error of the spline, rather than on a fixed number of steps.
Existence for even degree (\Cref{sec:emp_even}) and for mixed boundary conditions is only checked numerically.
The elimination of more variables for efficiency in case of equidistant knots (\Cref{sec:meth_equidistant}) remains an open research question.
Finally, it remains to show which applications can profit from higher degree splines with the improved accuracy, e.g. in learning-based methods that fit splines inside the training loop, or in trajectory planning and derivative estimation, where high-order derivatives are used directly.

\section{AI Use Statement}
The method, its derivation, and a first implementation in SymPy were developed by the authors without AI assistance.
Generative AI tools were then used to reimplement it in NumPy and C, to design and run the experiments and the comparison with other software, and to draft and edit parts of the text.
Generative AI was also used to check the theory section from which only minor suggestions were adopted.
All results were checked by the authors.


\bibliographystyle{ACM-Reference-Format}
\bibliography{references}

\appendix

\section{Composition of the Random Set}\label{app:randomset}
\Cref{tab:randomset} lists the 8763 problems of the random set (\Cref{sec:emp_setup}) by data, BC, knots, and degree.
Every problem draws these four properties independently and with equal probability, and its number of knots uniformly.
The counts are not exactly equal, because explosive splines were removed afterwards.

\begin{table}[ht]
    \centering
    \small
    \begin{tabular}{llrr}
        \toprule
        & Property & Problems & Share \\
        \midrule
        Smooth data & sum of three sinusoids & 1105 & 12.6\,\% \\
        & damped oscillation & 1184 & 13.5\,\% \\
        & exponential function & 1198 & 13.7\,\% \\
        & Runge function $1/(1+a(x-c)^2)$ & 1183 & 13.5\,\% \\
        \midrule
        Rough data & three sinusoids with a kink & 772 & 8.8\,\% \\
        & three sinusoids with a jump in the second derivative & 765 & 8.7\,\% \\
        & three sinusoids with a jump & 748 & 8.5\,\% \\
        & three sinusoids with noise & 674 & 7.7\,\% \\
        & Brownian path & 600 & 6.8\,\% \\
        & independent standard normal values & 534 & 6.1\,\% \\
        \midrule
        BC & natural & 4437 & 50.6\,\% \\
        & clamped & 4326 & 49.4\,\% \\
        \midrule
        Knots & equidistant & 1956 & 22.3\,\% \\
        & jittered (shifted by up to $\pm40\,\%$ of the spacing) & 1989 & 22.7\,\% \\
        & uniformly random & 1825 & 20.8\,\% \\
        & graded (geometric, last interval $10^3$ times the first) & 1075 & 12.3\,\% \\
        & clustered (pairs of knots $10^{-3}$ spacings apart) & 1918 & 21.9\,\% \\
        \midrule
        Degree & $d=3,5,7$ & 2496 & 28.5\,\% \\
        & $d=9,\dots,15$ & 3068 & 35.0\,\% \\
        & $d=17,\dots,25$ & 3199 & 36.5\,\% \\
        \midrule
        All problems & & 8763 & 100\,\% \\
        \bottomrule
    \end{tabular}
    \caption{Composition of the random set.
    The noise has a standard deviation between $10^{-6}$ and $10^{-1}$.
    Clamped BC prescribe the derivatives of the generating function, and zero for Brownian paths and random values.}
    \label{tab:randomset}
\end{table}



\section{\texorpdfstring{\matlab and \maple}{MATLAB and Maple}}\label{app:commercial}
The commercial systems \matlab and \maple construct interpolating splines of arbitrary degree, but they are closed source, and neither computes the splines of \Cref{def:d_spline} reliably.
The main text therefore includes them only in the overall ranking (\Cref{sec:emp_ranking}).
We ran \matlab's \texttt{spapi} \cite{mathworks_spapi} (R2024b, Curve Fitting Toolbox 24.2) and \maple's \texttt{CurveFitting} routines (\maple 2025.1) on the random set.
We measured the error against the same reference splines and applied the budget of 10\,s per spline of \Cref{sec:emp_setup}.

\paragraph{Setup.}
\texttt{spapi} imposes derivative conditions by repeating a data site.
For clamped BC, we repeat each end site $\lceil d/2\rceil$ times and place the knots at the data sites with $d+1$ coincident end knots (\texttt{augknt}), which gives the spline of \Cref{def:d_spline}.
Natural BC cannot be expressed in this way, so \matlab covers only clamped BC.
\maple's symbolic routine \texttt{Spline} accepts natural BC and, as a matrix of linear conditions, clamped BC.
It computes in decimal software floating point, which we set to 17 digits instead of the default 10, so that \maple has no disadvantage in precision.
Its numeric functionality \texttt{ArrayInterpolation} computes in double precision but accepts only natural BC, and it does not return for 245 problems of the random set.
On each problem, we take the better result of the two routines.

\begin{table}[ht]
    \centering
    \small
    \begin{tabular}{lllcccccc}
        \toprule
        BC & Method & & $d=5$ & $d=9$ & $d=13$ & $d=17$ & $d=21$ & $d=25$ \\
        \midrule
        natural & Inherent sensitivity & median & $10^{-16}$ & $10^{-14}$ & $10^{-13}$ & $10^{-13}$ & $10^{-14}$ & $10^{-13}$ \\
         &  & 90\,\% & $10^{-13}$ & $10^{-12}$ & $10^{-7}$ & $10^{0}$ & $10^{-10}$ & $10^{-10}$ \\
        \cmidrule(l){2-9}
         & KD+IR & median & $10^{-15}$ & $10^{-14}$ & $10^{-13}$ & $10^{-13}$ & $10^{-14}$ & $10^{-12}$ \\
         &  & 90\,\% & $10^{-14}$ & $10^{-13}$ & $10^{-8}$ & $10^{-1}$ & $10^{-10}$ & $10^{-7}$ \\
         & SciPy & median & $10^{-15}$ & $10^{-11}$ & $10^{-6}$ & $10^{-2}$ & $10^{1}$ & $10^{6}$ \\
         &  & 90\,\% & $10^{-13}$ & $10^{-8}$ & $10^{2}$ & $10^{6}$ & $10^{8}$ & $10^{13}$ \\
         & \maple, symbolic & median & $10^{-9}$ & $10^{-5}$ & $10^{-3}$ & $10^{0}$ & $10^{0}$ & $10^{1}$ \\
         &  & 90\,\% & $10^{-4}$ & $10^{0}$ & $10^{0}$ & $10^{2}$ & $10^{4}$ & $10^{3}$ \\
         &  & result & 100\,\% & 100\,\% & 75\,\% & 44\,\% & 29\,\% & 18\,\% \\
         & \maple, numeric & median & $10^{-10}$ & $10^{-5}$ & $10^{-2}$ & $10^{0}$ & $10^{0}$ & $10^{0}$ \\
         &  & 90\,\% & $10^{-5}$ & $10^{0}$ & $10^{1}$ & $10^{3}$ & $10^{3}$ & $10^{3}$ \\
         &  & result & 100\,\% & 100\,\% & 100\,\% & 100\,\% & 84\,\% & 66\,\% \\
         & \matlab & & \multicolumn{6}{c}{natural BC cannot be expressed} \\
        \midrule
        clamped & Inherent sensitivity & median & $10^{-16}$ & $10^{-15}$ & $10^{-14}$ & $10^{-13}$ & $10^{-13}$ & $10^{-12}$ \\
         &  & 90\,\% & $10^{-13}$ & $10^{-12}$ & $10^{-6}$ & $10^{-4}$ & $10^{-10}$ & $10^{-8}$ \\
        \cmidrule(l){2-9}
         & KD+IR & median & $10^{-15}$ & $10^{-14}$ & $10^{-13}$ & $10^{-12}$ & $10^{-12}$ & $10^{-10}$ \\
         &  & 90\,\% & $10^{-14}$ & $10^{-13}$ & $10^{-6}$ & $10^{-3}$ & $10^{-6}$ & $10^{-2}$ \\
         & SciPy & median & $10^{-15}$ & $10^{-14}$ & $10^{-13}$ & $10^{-11}$ & $10^{-9}$ & $10^{-7}$ \\
         &  & 90\,\% & $10^{-13}$ & $10^{-11}$ & $10^{-3}$ & $10^{0}$ & $10^{-5}$ & $10^{-3}$ \\
         & \maple, symbolic & median & $10^{-10}$ & $10^{-5}$ & $10^{-2}$ & $10^{0}$ & $10^{2}$ & $10^{3}$ \\
         &  & 90\,\% & $10^{-5}$ & $10^{0}$ & $10^{1}$ & $10^{4}$ & $10^{7}$ & $10^{9}$ \\
         &  & result & 100\,\% & 100\,\% & 74\,\% & 42\,\% & 24\,\% & 14\,\% \\
         & \matlab & median & $10^{-13}$ & $10^{-9}$ & $10^{-4}$ & $10^{1}$ & $10^{2}$ & $10^{3}$ \\
         &  & 90\,\% & $10^{-9}$ & $10^{0}$ & $10^{10}$ & $10^{10}$ & $10^{7}$ & $10^{8}$ \\
         &  & result & 100\,\% & 100\,\% & 100\,\% & 94\,\% & 90\,\% & 88\,\% \\
        \bottomrule
    \end{tabular}
    \caption{RME on the random set for selected degrees, rounded to powers of ten, median and 90th percentile, and the inherent sensitivity.
    Result: share of the problems on which \maple or \matlab returns a result within 10\,s. Their errors are computed on these problems only.
    KD+IR and SciPy return a result on every problem.}
    \label{tab:commercial}
\end{table}

\paragraph{Accuracy.}
Both systems are less accurate than KD+IR at every degree (\Cref{tab:commercial}).
With clamped BC at $d=13$, \texttt{spapi} has a median RME of $10^{-4}$, against $10^{-13}$ for SciPy and KD+IR.
\maple is inaccurate with natural BC already at $d=5$, where its symbolic routine has a median RME of $10^{-9}$, against $10^{-15}$ for KD+IR.
With increasing degree, both systems also fail to return a result within the time constraint more often.
At $d=25$ with clamped BC, \matlab returns a result for 88\,\% of the problems and \maple for only 14\,\%.

\section{Limits at Very High Degree}\label{app:limits}\label{sec:emp_limits}
\begin{figure}[t]
    \centering
    \includegraphics[width=\textwidth]{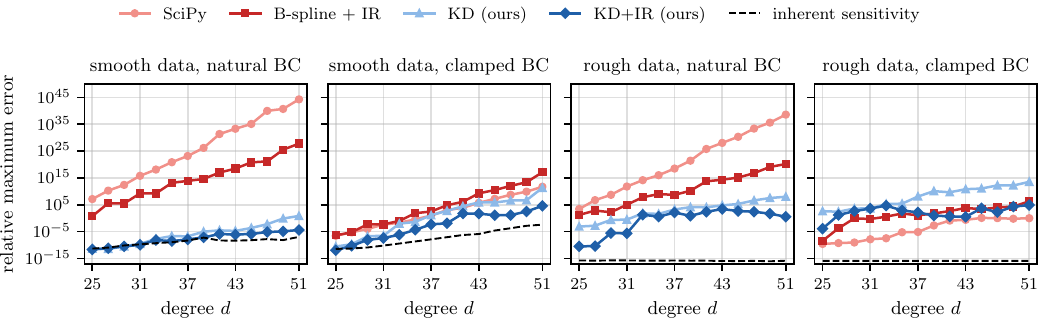}
    \caption{Relative maximum error at very high degree, median over the problems with $n=40$ and $n=60$ knots, including explosive splines.
    Dashed: inherent sensitivity.}
    \label{fig:limits}
\end{figure}

The random set ends at $d=25$.
For higher degrees, we use a second set with $\sin$ and exponential data (smooth) and standard normal values (rough), on equidistant or random knots, with natural and clamped BC.
A natural spline of degree $d$ needs at least $(d+1)/2$ knots (\Cref{sec:min_num_knots}), so we use $n=40$ and $n=60$ knots.
\Cref{fig:limits} shows the median RME.

\section{Public Time Series}\label{app:series}
\begin{table}[ht]
    \centering
    \small
    \begin{tabular}{llll}
        \toprule
        Series & Source & Rate & Time unit as stored \\
        \midrule
        10-year Treasury yield & FRED, DGS10 \cite{fred_dgs10} & daily & ns (pandas), s (Unix) \\
        2\,m temperature, Bielefeld, Jan.\ 2024 & Open-Meteo, ERA5 \cite{open_meteo,hersbach_era5_2020} & hourly & s (Unix) \\
        BTC/USDT close, from Jan.\ 2024 & Binance \cite{binance_klines} & hourly & ms (Unix) \\
        MAV position $x$, sequence MH01 & EuRoC \cite{burri_euroc_2016} & 20\,Hz & ns \\
        Quadrotor altitude, local and GNSS & PX4 flight log \cite{px4_log} & 10\,Hz, 5\,Hz & \textmu s since boot \\
        \bottomrule
    \end{tabular}
    \caption{Public time series of \Cref{sec:emp_units}.
    FRED is used twice, with time in nanoseconds and in seconds.}
    \label{tab:series}
\end{table}

\begin{figure}[ht]
    \centering
    \includegraphics[width=0.95\textwidth]{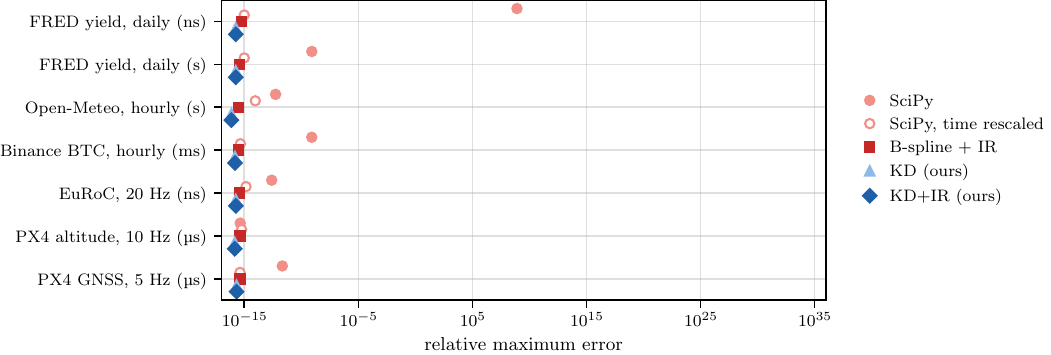}
    \caption{Cubic splines with natural BC of the public time series, as in \Cref{fig:units}.}
    \label{fig:units_cubic}
\end{figure}

\Cref{fig:units_cubic} repeats \Cref{fig:units} with cubic splines and natural BC.
SciPy still depends on the knot spacings, but less than for quintic splines.
For the FRED series in nanoseconds, its RME is about $10^{9}$.
On the other series, its RME is up to six orders of magnitude larger than with the time rescaled. 
B-spline + IR, KD, and KD+IR are accurate on every series.

\section{Ranking by Category}\label{app:ranking}
\Cref{tab:ranking_categories} repeats the ranking of \Cref{sec:emp_ranking} within subcategories of the random set, with the same rules.
Smooth and rough data are defined as in \Cref{sec:emp_setup}.
KD+IR ranks first and KD second in every category, and both rank significantly before the B-spline methods, \matlab, and \maple.
B-spline + IR ranks before SciPy in every category except with clamped BC, where the two do not differ significantly (3.02 against 2.99, critical difference 0.11).
Among the commercial systems, \maple ranks before \matlab except with clamped BC, the only ones that \matlab can impose.
Even in the worst category, clamped BC, our two methods combined are the most accurate on 80\,\% of the problems.

\begin{table}[ht]
    \centering
    \small
    \setlength{\tabcolsep}{2.8pt}
    \begin{tabular}{lrcccccccc}
        \toprule
        Category & Problems & KD+IR & KD & B-spline + IR & SciPy & \matlab & \maple & CD & Ours best \\
        \midrule
        Random set & 8763 & \textbf{1.49} & 2.22 & 3.18 & 3.51 & 5.59 & 5.01 & 0.08 & 88\,\% \\
        \midrule
        Natural & 4437 & \textbf{1.33} & 1.89 & 3.33 & 4.02 & 5.97 & 4.45 & 0.11 & 95\,\% \\
        Clamped & 4326 & \textbf{1.64} & 2.56 & 3.02 & 2.99 & 5.19 & 5.59 & 0.11 & 80\,\% \\
        \midrule
        Smooth data & 4670 & \textbf{1.46} & 1.89 & 3.44 & 3.73 & 5.65 & 4.84 & 0.11 & 94\,\% \\
        Rough data & 4093 & \textbf{1.52} & 2.60 & 2.88 & 3.27 & 5.52 & 5.22 & 0.12 & 82\,\% \\
        \midrule
        $d=3,\dots,7$ & 2496 & \textbf{1.61} & 1.98 & 3.18 & 3.41 & 5.59 & 5.23 & 0.15 & 90\,\% \\
        $d=9,\dots,15$ & 3068 & \textbf{1.42} & 2.24 & 3.15 & 3.62 & 5.65 & 4.92 & 0.14 & 89\,\% \\
        $d=17,\dots,25$ & 3199 & \textbf{1.45} & 2.40 & 3.21 & 3.49 & 5.52 & 4.93 & 0.13 & 85\,\% \\
        \midrule
        Equidistant knots & 1956 & \textbf{1.41} & 2.19 & 3.15 & 3.48 & 5.57 & 5.20 & 0.17 & 92\,\% \\
        Jittered knots & 1989 & \textbf{1.42} & 2.18 & 3.17 & 3.50 & 5.59 & 5.14 & 0.17 & 91\,\% \\
        Random knots & 1825 & \textbf{1.52} & 2.16 & 3.29 & 3.58 & 5.59 & 4.88 & 0.18 & 87\,\% \\
        Graded knots & 1075 & \textbf{1.70} & 1.96 & 3.57 & 3.79 & 5.79 & 4.20 & 0.23 & 84\,\% \\
        Clustered knots & 1918 & \textbf{1.49} & 2.52 & 2.89 & 3.35 & 5.48 & 5.28 & 0.17 & 84\,\% \\
        \bottomrule
    \end{tabular}
    \caption{Mean rank of the six methods within categories of the random set (rank 1: smallest RME; a method without result ranks last).
    CD: critical difference of the Nemenyi test ($\alpha=0.05$); two methods differ significantly if their mean ranks differ by more than CD.
    Ours best: share of problems on which KD+IR or KD ranks first.}
    \label{tab:ranking_categories}
\end{table}

\end{document}